\documentclass[aip,jcp,reprint,longbibliography,noeprint,citeautoscript]{revtex4-1}

\usepackage{graphicx}
\usepackage{amssymb,amsmath}
\usepackage{siunitx}
\usepackage{natbib}
\usepackage[colorlinks=true,linkcolor=black,citecolor=black,urlcolor=black]{hyperref}

\begin{document}

\title{Economised open path integrals for nuclear momentum distributions}

\author{Hengtai Zheng}
\affiliation{Laboratory of Computational Science and Modelling,
Institut des Mat\'eriaux,
\'Ecole Polytechnique F\'ed\'erale de Lausanne,
1015 Lausanne, Switzerland}

\author{David E. Manolopoulos}
\affiliation{Department of Chemistry, University of Oxford, Physical and Theoretical Chemistry Laboratory, South Parks Road,
Oxford, OX1 3QZ, UK}

\author{Michele Ceriotti}
\email{michele.ceriotti@epfl.ch}
\affiliation{Laboratory of Computational Science and Modelling,
Institut des Mat\'eriaux,
\'Ecole Polytechnique F\'ed\'erale de Lausanne,
1015 Lausanne, Switzerland}

\date{\today}

\begin{abstract}
We extend the economised path integral approach to the calculation of quantum momentum distributions using open paths. The internal normal-mode frequencies of the open path are determined by jointly fitting its harmonic mean-square radius of gyration and end-to-end variance over the range of physical frequencies of the system of interest. The construction retains the open-chain normal-mode transformation and the standard estimators of the Trotter open path integral, preserving the symmetry of the open chain polymer spring matrix exactly. The resulting harmonic fitting errors decrease substantially faster with bead number than those obtained using Trotter frequencies over the range examined. We test the method on a one-dimensional quartic oscillator and on proton momentum distributions in hexagonal ice at $271\,\mathrm{K}$. For the quartic oscillator, 8 Eco beads give agreement with a diagonalisation benchmark comparable to that obtained with 32 Trotter beads. For hexagonal ice, the 16-bead Eco distribution closely follows the converged 64-bead Trotter momentum distribution. Using a machine-learned interatomic potential, we apply the method to water confined in MOF-801 and to the ferroelectric material potassium dihydrogen phosphate (KDP). These applications find little impact of water crowding on the radial proton momentum distribution in MOF-801 and no evidence of a secondary maximum in the momentum profile along the hydrogen bond in KDP.
\end{abstract}

\maketitle
\section{Introduction}

Molecular dynamics (MD) is widely used to study the equilibrium and dynamical properties of materials at the atomic scale. Classical MD treats each nucleus as a point particle with a definite position and momentum at every instant. In quantum mechanics, the position and momentum operators do not commute, so the two quantities cannot simultaneously have well-defined values. The resulting differences between classical and quantum predictions for material properties are known as nuclear quantum effects (NQEs).\cite{Markland2018} These effects are particularly important for light nuclei such as hydrogen, whose zero-point motion remains appreciable at room temperature.\cite{Cheng2016,Morrone2008,Ceriotti2010a} In liquid water, for example, NQEs influence both hydrogen bonding and molecular diffusion.\cite{Habershon2009}

The momentum distribution offers a particularly direct way to probe these effects. At a given temperature, classical statistical mechanics predicts the same Maxwell--Boltzmann momentum distribution for a proton in liquid water, in ice, or in a molecular pore,
\begin{equation}
n_{\mathrm{cl}}(\mathbf{p}) =
\left(\frac{\beta}{2\pi m}\right)^{3/2}e^{-\beta p^2/2m},
\end{equation}
where $p=|\mathbf{p}|$, $m$ is the nuclear mass, and $\beta=1/(k_{\mathrm B}T)$. This independence from the interatomic potential distinguishes the classical momentum distribution from the classical position distribution, which is proportional to $e^{-\beta V(\mathbf{q})}$ for nuclear coordinates $\mathbf{q}$.\cite{Lin2010} The quantum momentum distribution of a tagged nucleus is
\begin{equation}
n(\mathbf{p}) =
\frac{1}{Z}\,\langle\mathbf{p}|\mathrm{tr}'\!
\left[e^{-\beta\hat{H}}\right]|\mathbf{p}\rangle,
\end{equation}
where $\hat{H}$ is the Hamiltonian, $Z=\mathrm{tr}[e^{-\beta\hat{H}}]$, and $\mathrm{tr}'$ denotes the trace over all other untagged nuclei. Its shape depends on how the surrounding atoms confine the tagged nucleus and can reveal differences between molecular directions.\cite{Ceriotti2012,Ceriotti2014,Kapil2018}

The mean kinetic energy depends only on the second moment of this distribution,
\begin{equation}
\langle\mathcal{T}\rangle =
\int \mathrm{d}^3\mathbf{p}\,\frac{|\mathbf{p}|^2}{2m}\,n(\mathbf{p}).
\end{equation}
When heavy ice melts, for example, the deuteron momentum distribution broadens along one molecular direction and narrows along another. These changes largely cancel in the mean kinetic energy.\cite{Romanelli2013} Deep inelastic neutron scattering (DINS) measures neutron Compton profiles, which are projections of the nuclear momentum distribution along the direction of momentum transfer. Measurements along several directions can be used to reconstruct the three-dimensional momentum distribution.\cite{Andreani2005,Reiter2002}
Comparing calculated and measured profiles therefore provides both insight into nuclear quantum effects and an experimental test of the interatomic potential.\cite{Morrone2008,Kapil2018}

Path integral molecular dynamics (PIMD) samples quantum equilibrium properties by representing each nucleus as a classical ring polymer of $P$ beads connected by harmonic springs.\cite{Feynman1965,Chandler1981,Parrinello1984} Calculating $n(\mathbf{p})$ requires access to off-diagonal elements of the thermal Boltzmann operator in the position representation $\langle \mathbf{q}|e^{-\beta\hat{H}}|\mathbf{q'}\rangle$. Established approaches include open-path and displaced-path PIMD.\cite{Morrone2007,Lin2010,Kapil2018} In the open-path formulation, the path of the tagged nucleus is opened while the other paths remain closed. The momentum distribution follows from the Fourier transform of the end-to-end distribution. Kapil \textit{et al.} showed that the physical endpoints can be integrated out analytically, leaving a $P$-bead open chain and a Gaussian endpoint kernel.\cite{Kapil2018} The calculation must converge with respect to both the number of beads and the sampling of the end-to-end separation. Reducing the bead count therefore allows more sampling for a given computational cost.

Several methods accelerate convergence with bead number. Higher-order actions, including the Takahashi--Imada and Suzuki--Chin schemes, introduce corrections involving gradients of the physical potential.\cite{Takahashi1984,Suzuki1995,Chin1997} For 4th order Suzuki--Chin PIMD, the resulting Hessian--vector products can be evaluated by finite differences, at the cost of additional force evaluations.\cite{Kapil2016} Path integral generalised Langevin equation thermostatting (PIGLET) uses coloured-noise thermostats fitted to harmonic reference data to accelerate the convergence of equilibrium observables such as the kinetic energy.\cite{Ceriotti2011,Ceriotti2012}
The most recent approach is to use an economised (Eco) path integral,\cite{Zeng2026} which retains the normal modes of the closed ring polymer and optimises its internal spring frequencies to fit the exact harmonic mean-square radius of gyration over a chosen frequency range. The fit is performed before the simulation, which then uses standard Trotter-like evaluations of the physical potential and forces. This allows one to obtain more rapid convergence with respect to the bead count by changing just a few lines of a standard Trotter path integral code.\cite{Zeng2026}

In Section~II, we extend the economised path integral approach to open paths by fitting both the harmonic mean-square radius of gyration and the end-to-end variance of the open path. In Section~III, we benchmark the method against Hamiltonian diagonalisation for a one-dimensional quartic oscillator and calculate proton momentum distributions in q-TIP4P/F hexagonal ice at $271\,\mathrm{K}$ and in water confined in MOF-801, a metal--organic framework of interest for atmospheric water harvesting.\cite{Kim2017,Lamaire2024} We then compare the calculated proton momentum profile along the hydrogen bond in potassium dihydrogen phosphate (KDP) at $130\,\mathrm{K}$ with neutron Compton scattering measurements.\cite{Reiter2002a} We also discuss what the momentum profile can tell us about the nature of proton tunnelling in KDP. Our findings are summarised in Section~IV.

\section{Theory}

\def\p{\boldsymbol{p}}
\def\f{\boldsymbol{f}}

\subsection{The Trotter open path integral}
For simplicity, we shall develop the theory for a one-dimensional problem and then discuss its multidimensional generalisation in Section III.B. Thus we begin with a one-dimensional Hamiltonian of the form
\begin{equation}
\hat{H} = \frac{\hat{p}^2}{2m}+V(\hat{q}).
\end{equation}

We wish to compute the momentum distribution, which is a diagonal element of the normalised thermal Boltzmann operator in the momentum representation
\begin{equation}
n(p) = \frac{1}{Z}\langle p|e^{-\beta \hat{H}}|p\rangle,
\end{equation}
with $Z={\rm tr}[e^{-\beta\hat{H}}]$. This can be written as the Fourier transform
\begin{equation}
n(p) = \frac{1}{2\pi\hbar}\int \mathrm{d}s\, e^{is p/\hbar}N(s),
\end{equation}
of an end-to-end distribution
\begin{equation}
N(s) = \frac{1}{Z}\int \mathrm{d} q\, \left\langle q-\frac{s}{2}|e^{-\beta\hat{H}}|q+\frac{s}{2}\right\rangle,
\end{equation}
which can be computed from an open path PIMD simulation as
\begin{equation}
N(s) = \lim_{P\to\infty}N_P(s), \qquad
N_P(s) = \frac{\langle e^{-(s-\Delta q)^2/2\sigma_P^2}\rangle_o}{\langle e^{-\Delta q^2/2\sigma_P^2}\rangle_o},
\end{equation}
where $\sigma_P^2 =\beta\hbar^2/mP$, $\Delta q = q_P-q_1$ and the angular brackets denote the open path integral average
\begin{equation}
\langle\cdots\rangle_\text{o} = \frac{\displaystyle\int \mathrm{d}\mathbf{p}\int\mathrm{d}\mathbf{q}\, e^{-\beta_PH_P^{(\text{o})}(\mathbf{p}, \mathbf{q})}(\cdots)}{\displaystyle\int\mathrm{d}\mathbf{p}\int\mathrm{d}\mathbf{q}\, e^{-\beta_PH_P^{(\text{o})}(\mathbf{p}, \mathbf{q})}}.
\end{equation}

For the Trotter discretisation, the $P$-bead open chain polymer Hamiltonian
$H_P^{(\text{o})}(\mathbf{p},\mathbf{q})$ is obtained from the usual ring
polymer Hamiltonian by removing the spring connecting beads $P$ and $1$,
\begin{equation}
H_P^{(\text{o})}(\mathbf{p},\mathbf{q}) =
\sum_{j=1}^{P}\left[\frac{p_j^2}{2m}+V(q_j)\right]
+\sum_{j=1}^{P-1}\frac{1}{2}m\omega_P^2(q_j-q_{j+1})^2,
\end{equation}
where $P$ is the number of path integral beads, $\beta_P=\beta/P$, and
$\omega_P=1/(\beta_P\hbar)$. It is convenient for what follows to write the
harmonic spring potential in Eq.~(10) as
\begin{equation}
\frac{1}{2}m\omega_P^2\sum_{j=1}^{P-1}(q_j-q_{j+1})^2
= \frac{1}{2}m\omega_P^2\mathbf{q}^{\mathrm T}K\mathbf{q}
\equiv U(\mathbf{q}),
\end{equation}
where $K$ is a dimensionless spring matrix. For the Trotter open chain,
$K$ is tridiagonal,
\begin{equation}
K =
\begin{pmatrix}
 1 & -1 &                &                &    &   \\
-1 &  2 & -1             &                &    &   \\
   & -1 &  2             & \smash{\ddots}  &    &   \\
   &    & \smash{\ddots} & \smash{\ddots}  & -1 &   \\
   &    &                & -1             &  2 & -1 \\
   &    &                &                & -1 &  1
\end{pmatrix},
\end{equation}
with all omitted entries equal to zero. In terms of the open-chain normal
modes, this matrix can be written as
\begin{equation}
K_{ij} = \sum_{k=1}^{P-1}
\left(\frac{\omega_k}{\omega_P}\right)^2 C_{ki}C_{kj},
\end{equation}
where the normal-mode frequencies are
\begin{equation}
\omega_k = 2\omega_P\sin\left(\frac{k\pi}{2P}\right),
\end{equation}
and the elements of the orthogonal bead-to-normal-mode transformation
matrix are
\begin{equation}
C_{kj} = \sqrt{\frac{2-\delta_{k0}}{P}}
\cos\left(\frac{\pi(j-\tfrac{1}{2})k}{P}\right).
\end{equation}
Here $j=1,\ldots,P$ labels the beads, $k=0,\ldots,P-1$ labels the normal
modes, and $\delta_{k0}$ is the Kronecker delta. The centroid mode $k=0$
has zero spring frequency because
\begin{equation}
\sum_{j=1}^{P}K_{ij} = 0.
\end{equation}

The Trotter spring matrix $K$ is both symmetric and persymmetric,
\begin{equation}
K_{ij} = K_{ji}, \qquad K_{ij} = K_{P+1-j,P+1-i},
\end{equation}
so it is bisymmetric. Its normal-mode expansion also gives it a
Toeplitz-plus-Hankel structure. Defining
\begin{equation}
\kappa_n = \frac{1}{P}\sum_{k=1}^{P-1}
\left(\frac{\omega_k}{\omega_P}\right)^2
\cos\left(\frac{\pi k n}{P}\right),
\end{equation}
we can write
\begin{equation}
K_{ij} = \kappa_{i-j} + \kappa_{i+j-1},
\end{equation}
where $\kappa_n$ is even and $2P$-periodic. The first term is constant
along diagonals (Toeplitz), and the second is constant along
anti-diagonals (Hankel). Both terms are generated by the same sequence
$\kappa_n$. The open path Eco method we shall discuss in the next section preserves this structure by varying the
frequencies $\omega_k$ while retaining the Trotter transformation matrix $C$.

\subsection{The economised open path integral}

In the closed-path Eco method,\cite{Zeng2026} the ring polymer normal-mode transformation is retained and the internal spring frequencies $\omega_k$ are adjusted so that the finite-$P$ mean-square radius of gyration approximates the infinite-$P$ harmonic value,
\begin{align}
R_{\text{c}}^2(\omega)
&= \frac{1}{\beta m\omega^2}
\left[\frac{\beta\hbar\omega}{2}
\coth\left(\frac{\beta\hbar\omega}{2}\right)-1\right]
\nonumber\\
&\approx \frac{1}{\beta m}\sum_{k=1}^{P-1}
\frac{1}{\omega^2+\omega_k^2}.
\end{align}
The frequencies are fitted by minimising the root-mean-square fractional error in $R_{\text{c}}^2(\omega)$ over the range of physical frequencies $0<\omega\le\omega_{\max}$ of interest. The condition $\omega_k=\omega_{P-k}$ leaves $\lfloor P/2\rfloor$ independent internal frequencies and preserves the symmetric circulant structure of the closed path spring matrix.\cite{Zeng2026}

For the open chain, we retain the transformation matrix $C$ in Eq.~(15) and vary the $P-1$ internal spring frequencies. As shown in Sec.~II.A, this preserves the Toeplitz-plus-Hankel structure of $K$. The open path has two harmonic quantities of interest, its mean-square radius of gyration and its end-to-end variance, the latter of which is more directly connected to the momentum distribution. We determine the spring frequencies by fitting these two quantities simultaneously.

The first target is the harmonic mean-square radius of gyration
$R^2(\omega)$ about the path centroid. Its continuum value and
finite-$P$ approximation are
\begin{align}
R^2(\omega)
&= \frac{1}{2\beta m\omega^2}
\left[\beta\hbar\omega\coth(\beta\hbar\omega)-1\right]
\nonumber\\
&\approx \frac{1}{\beta m}\sum_{k=1}^{P-1}
\frac{1}{\omega^2+\omega_k^2}
\equiv R_P^2(\omega).
\end{align}
The second target is the harmonic variance $S^2(\omega)$ of the
separation between the physical endpoints of the open path. Its continuum value and
finite-$P$ approximation are
\begin{align}
S^2(\omega)
&= \frac{2\hbar}{m\omega}\tanh\left(\frac{\beta\hbar\omega}{2}\right)
\nonumber\\
&\approx \frac{8}{\beta m}
\sum_{\substack{1\le k<P\\ k\ \mathrm{odd}}}
\frac{\cos^2(k\pi/2P)}{\omega^2+\omega_k^2}
+\Sigma_P^2(\omega)
\equiv S_P^2(\omega).
\end{align}
Only odd modes contribute to the variance of $q_P-q_1$ because the
even modes have equal amplitudes at the two outermost beads.
The physical endpoints of the path lie half an imaginary-time step beyond beads 1 and $P$. The correction $\Sigma_P^2(\omega)$ accounts for the additional fluctuations over these two half steps. For a harmonic oscillator, the sum of the two conditional endpoint variances is
\begin{equation}
\Sigma_P^2(\omega) = \frac{2\hbar}{m\omega}
\tanh\left(\frac{\beta\hbar\omega}{2P}\right).
\end{equation}
In the free-particle limit $\omega\to0$, the $P-1$ successive
displacements of the Trotter open chain are independent Gaussians,
each with variance $\sigma_P^2=\beta\hbar^2/(mP)$. The two endpoint
half steps together contribute another $\sigma_P^2$, since
$\Sigma_P^2(\omega)\to\sigma_P^2$ as $\omega\to 0$. Thus, for any $P$,
\begin{equation}
S_P^2(0) = (P-1)\sigma_P^2+\sigma_P^2
         = \frac{\beta\hbar^2}{m}
         = S^2(0).
\end{equation}
The Trotter approximation to the end-to-end variance therefore
becomes exact in the low-frequency limit.

We fit the internal spring frequencies by minimising the sum of the
mean-square fractional errors in $R_P^2(\omega)$ and $S_P^2(\omega)$
over the physical frequency range $0<\omega\le\omega_{\max}$. The
fractional errors are
\begin{equation}
\begin{aligned}
\epsilon_R(\omega) &=
\frac{R_P^2(\omega)-R^2(\omega)}{R^2(\omega)},\\
\epsilon_S(\omega) &=
\frac{S_P^2(\omega)-S^2(\omega)}{S^2(\omega)},
\end{aligned}
\end{equation}
and the joint fitting objective is
\begin{equation}
L(\{\omega_k\}) = \frac{1}{\omega_{\max}}
\int_0^{\omega_{\max}}
\left[\epsilon_R^2(\omega)+\epsilon_S^2(\omega)\right]
\,\mathrm{d}\omega.
\end{equation}
Throughout the fit, we hold the endpoint correction in $S_P^2(\omega)$ fixed at $\Sigma_P^2(\omega_{\max})$. For $P>1$, this correction is smaller than $S^2(\omega_{\max})$, the minimum of $S^2(\omega)$ over the fitting interval, so the target variance $S^2(\omega)-\Sigma_P^2(\omega_{\max})$ for the bead separation $q_P-q_1$ is positive throughout the interval.

In practice, we use the Levenberg-Marquardt method to minimise the non-linear least squares objective function in Eq.~(26), starting from the open-path Matsubara initial guess
\begin{equation}
\omega_k=\frac{k\pi}{\beta\hbar},
\qquad k=0,\ldots,P-1.
\end{equation}
The integral over $\omega$ is first discretised using the midpoint rule on a uniform grid of $M=\lceil 10\,x_{\rm max}\rceil$ points, where $x_{\rm max}=\beta\hbar\omega_{\rm max}$. We then parameterise the dimensionless frequencies $y_k=\beta\hbar\omega_k$ as
\begin{equation}
\begin{aligned}
y_1 &= e^{u_1}, \qquad y_2 = e^{u_2},\\
y_k &= y_{k-2}+e^{u_k}, \qquad 2<k<P,
\end{aligned}
\end{equation}
and use the Levenberg-Marquardt method to minimise the objective as a function of $\{u_k\}_1^{P-1}$, thereby restricting the search to ascending positive frequencies within each (even/odd) sector. The solution of a non-linear least squares problem is not guaranteed to be unique but we have found that we reach the same solution when we start from the open-path Trotter initial guess in Eq.~(14).

\begin{figure}[t]
    \centering
    \resizebox{0.85\columnwidth}{!}{\includegraphics{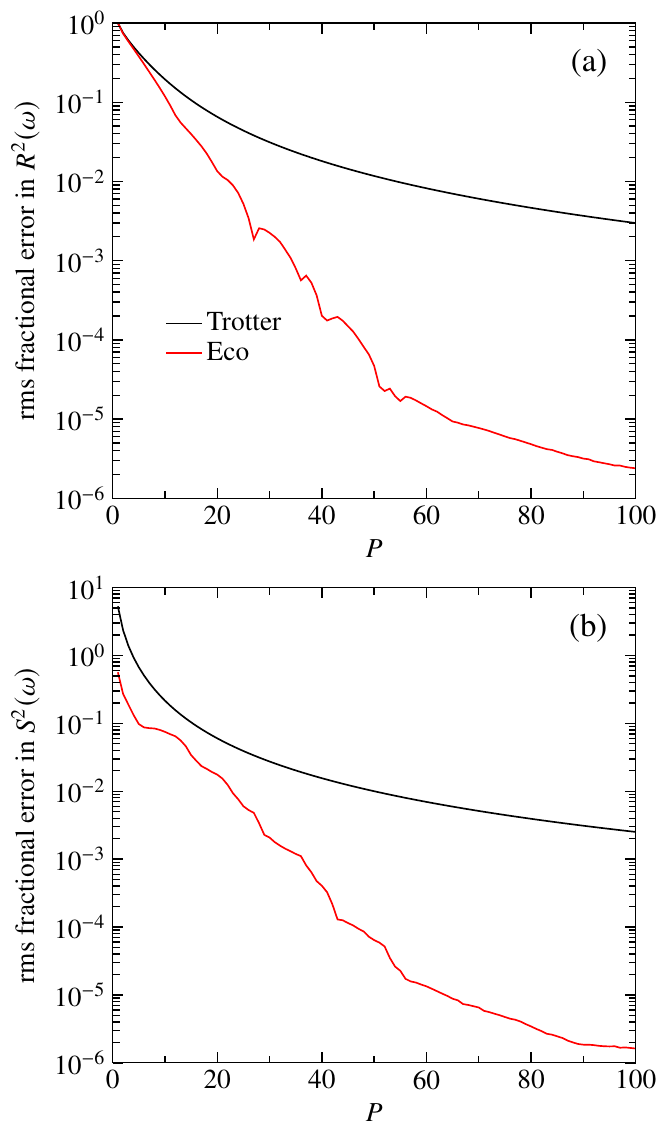}}
    \caption{Root-mean-square fractional errors in (a) $R^2(\omega)$ and (b) $S^2(\omega)$ for the Trotter and Eco path integrals when $\beta\hbar\omega_{\max} = 21.24$ (the value used for the hexagonal ice calculations in Sec.~III.B), as a function of $P$.}
    \label{fig:1}
\end{figure}

Fig.~\ref{fig:1} shows the rms fractional errors in $R^2(\omega)$ and $S^2(\omega)$ as a function of $P$ for the Trotter and Eco path integrals, with $x_{\rm max}=21.24$. As $P$ increases, the Trotter errors approach the expected $P^{-2}$ scaling, whereas the Eco errors decrease substantially more rapidly. The Eco rms fractional error in $R^2(\omega)$ exhibits local increases superimposed on an overall decrease, whereas the rms fractional error in $S^2(\omega)$ and the combined rms error $\sqrt{L}$ decrease monotonically over the range shown. The open-path fit jointly minimises the errors in $R^2(\omega)$ and $S^2(\omega)$, so an improvement in one can accompany a small deterioration in the other.

\begin{figure}[htbp]
    \centering

    \resizebox{0.85\columnwidth}{!}{\includegraphics{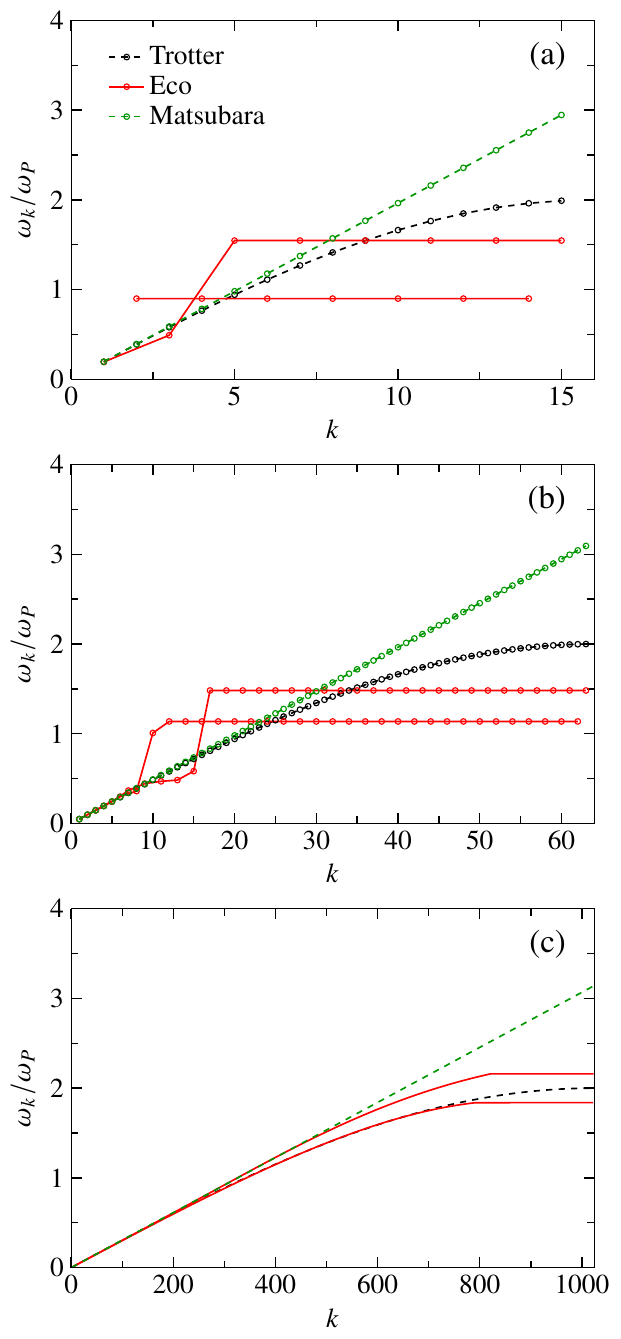}}

    \caption{Comparison of Trotter (black), Eco (red) and Matsubara (green) normal-mode frequencies when $\beta\hbar\omega_{\max}=21.24$ and (a) P = 16, (b) P = 64, (c) P = 1024. For Eco, the lines are drawn between $k$'s with the same parity (odd or even).}

    \label{fig:2}
\end{figure}

Fig.~\ref{fig:2} shows the Trotter and Eco open-chain normal-mode frequencies together with the Matsubara frequencies for $x_{\max}=21.24$. At $P=16$, the nonzero even Eco frequencies lie on a single plateau, while the odd frequencies reach a higher plateau after the first two odd modes. At $P=64$, both the even and odd Eco frequencies initially follow the Matsubara frequencies, with the even frequencies levelling off at a smaller $k$ and at a lower frequency than the odd ones. The plateaus are reminiscent of those found for closed-path Eco.\cite{Zeng2026} The final panel uses $P=1024$, far more beads than are needed at this value of $x_{\max}$, to show that the even low-frequency modes follow the Trotter frequencies whereas the odd low-frequency modes follow the Matsubara frequencies at large $P$.

\begin{figure}[htbp]
    \centering
    \resizebox{1\columnwidth}{!}{\includegraphics{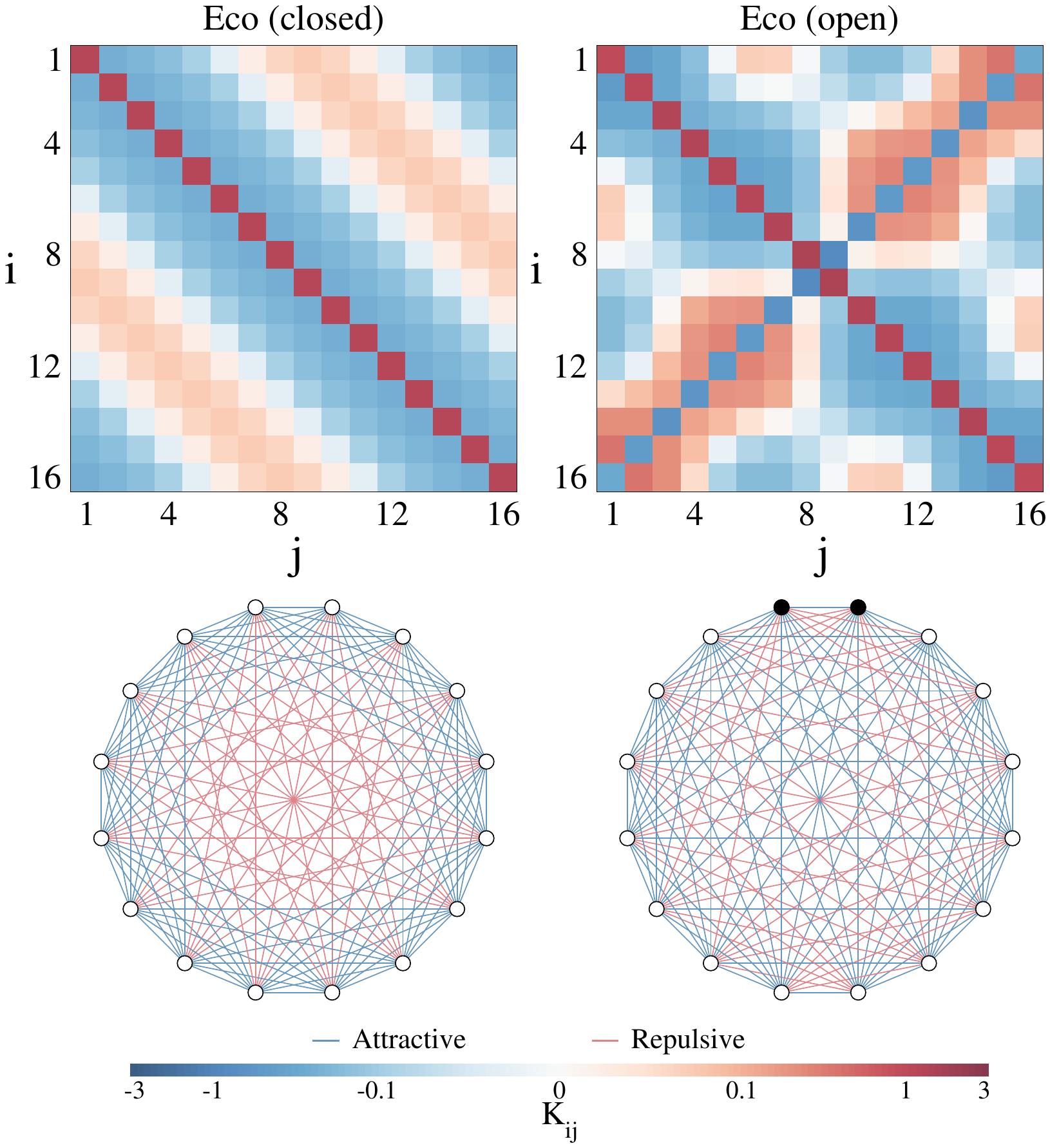}}
    \caption{Comparison of Eco closed path integral (left) and Eco open path integral (right) dimensionless spring matrix elements $K_{ij}$ when $\beta\hbar\omega_{\max}=21.24$, for 16 beads. The lower panels show graph representations of $K_{ij}$ in which the vertices are beads and the edges are harmonic springs, with the two end beads represented by black circles in the open path case.}
    \label{fig:3}
\end{figure}

Fig.~\ref{fig:3} compares the dimensionless Eco spring matrices for the closed and open paths at $P=16$. The closed-path matrix is circulant, so the attractive and repulsive couplings depend only on the separation of the beads around the ring. In the open-path matrix, the couplings between beads close to one another along the chain are predominantly attractive. There is also a band of attractive couplings along the antidiagonal, linking each bead to its counterpart under chain reversal. This band includes an attractive coupling between the two end beads. The resulting pattern remains bisymmetric but is no longer circulant. The optimised Eco couplings are thus markedly different for open and closed paths.

The more rapid convergence of $R^2(\omega)$ and $S^2(\omega)$ with respect to $P$ in the harmonic limit does not in itself imply that the Eco open path integral will converge more rapidly than the Trotter open path integral for anharmonic systems. We shall therefore begin Sec.~III by showing that Eco does indeed converge more rapidly than Trotter for two different anharmonic benchmark problems: a one-dimensional anharmonic potential and hexagonal water ice. We shall then move on to apply the Eco method to two further problems for which the proton momentum distribution is a potentially interesting observable: water adsorbed in MOF-801 and the hydrogen-bonded solid KDP.

\section{Results and discussion}

\subsection{One-dimensional anharmonic oscillator}

We first benchmark the Eco and Trotter open path integrals against Hamiltonian diagonalisation
for the anharmonic oscillator $V(q)=q^2/2+q^4/4$ at $\beta=8$, in units
where $m=\hbar=k_{\mathrm B}=1$. The reference momentum distribution is
obtained by diagonalising the Hamiltonian in a harmonic oscillator basis.
For the open path integral calculation, Fourier transformation of $N_P(s)$ gives
\begin{equation}
n_P(p) =
\sqrt{\frac{\beta_P}{2\pi}}\,e^{-\beta_Pp^2/2}
\frac{\langle\cos(p\Delta q)\rangle_{\mathrm o}}
     {\langle e^{-\Delta q^2/(2\beta_P)}\rangle_{\mathrm o}},
\end{equation}
where $\Delta q=q_P-q_1$ is the separation between the two outermost
beads.

\begin{figure}[t]
    \centering
    \includegraphics[width=0.85\columnwidth]{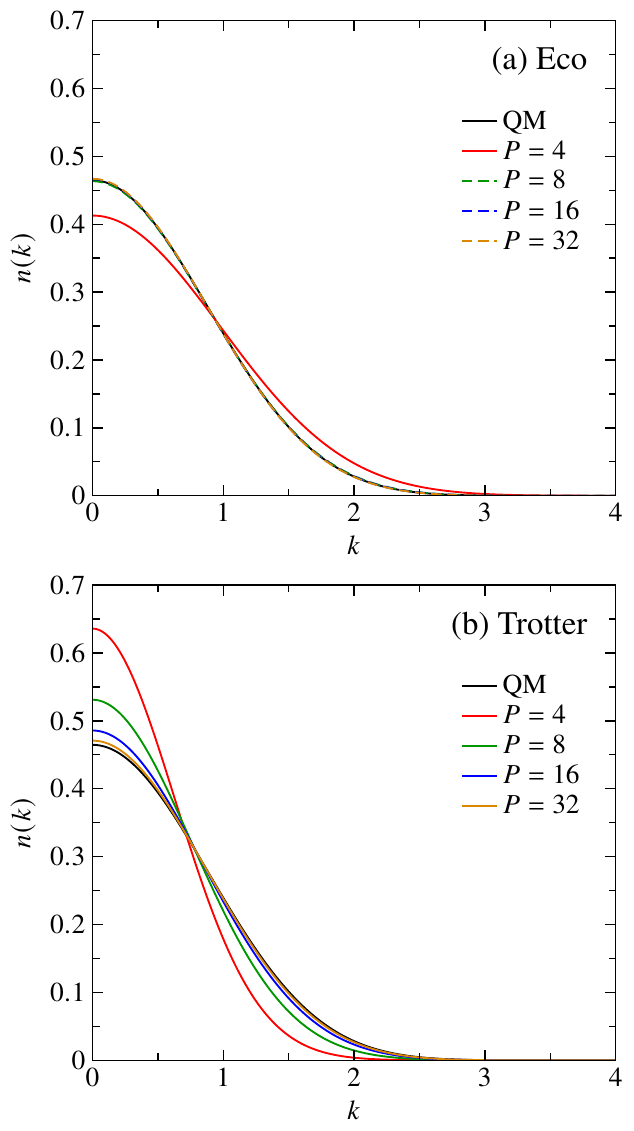}
    \caption{Momentum distribution of the one-dimensional anharmonic
    oscillator $V(q)=q^2/2+q^4/4$ at $\beta=8$, where $k=p/\hbar$.
    Only $k\geq0$ is shown because the distribution is even. QM denotes the quantum benchmark obtained by diagonalising the Hamiltonian.}
    \label{fig:4}
\end{figure}

The Eco frequencies for this model were optimised with $x_{\rm max}=\beta\hbar\omega_{\rm max}=32$. Fig.~\ref{fig:4} shows that the resulting 8-bead Eco result agrees with the diagonalisation benchmark to graphical accuracy, whereas the 8-bead Trotter result still shows a visible discrepancy. 32 Trotter beads are needed to achieve an accuracy comparable to that of 8 Eco beads.

\subsection{Hexagonal ice}

We next consider hexagonal ice at 271~K using the q-TIP4P/F water potential.\cite{Habershon2009} We start from a periodic, proton-disordered $3\times2\times2$ supercell of the eight-molecule orthorhombic cell of ice Ih, containing 96 water molecules at the experimental density of $0.917~\mathrm{g\,cm^{-3}}$. The simulations are performed in the NVT ensemble using the PILE-G thermostat, which combines global stochastic rescaling of the centroid velocity with local Langevin thermostats on the internal modes.\cite{Bussi2007, Ceriotti2010} To improve the sampling of the proton momentum distribution, we open the path of one proton in each water molecule and retain closed paths for the remaining nuclei. This approximation is justified by the weak correlations between protons in different molecules.\cite{Lin2011, Morrone2007, Morrone2008} The Eco frequencies are fitted with a cutoff of $4000~\mathrm{cm^{-1}}$, corresponding to $x_{\max}=\beta\hbar\omega_{\max}\simeq21.24$, and are shown in Fig.~\ref{fig:2}. We used a patched version of i-PI to combine the Eco frequencies with the same integration and thermostatting scheme as in the Trotter simulation.

\begin{figure}[t]
    \centering
    \resizebox{1\columnwidth}{!}{\includegraphics{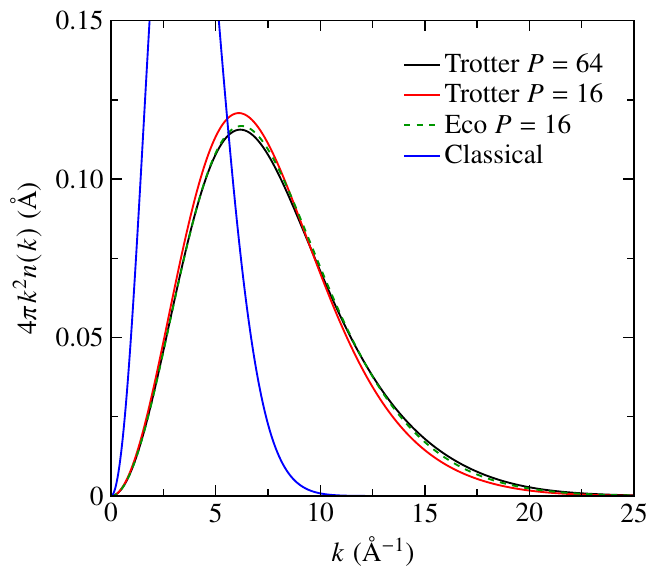}}

    \caption{Radial proton momentum distribution $4\pi k^2n(k)$ for hexagonal ice at $271\,\mathrm{K}$, where $k=p/\hbar$ and $n(k)$ denotes the spherically averaged momentum density in $k$-space.}

    \label{fig:5}
\end{figure}

Protons in ice near its normal melting point exhibit strong nuclear quantum effects, resulting in a substantial difference between the classical Maxwell--Boltzmann distribution and the path integral proton momentum distribution. Fig.~\ref{fig:5} shows that the radial quantum distribution is  broader and peaks at a higher momentum than the classical distribution. It also shows that the quantum distribution converges faster in the Eco calculation than in the Trotter calculation. The $P=16$ Eco result closely reproduces the $P=64$ Trotter reference with one quarter as many beads. Since this fourfold reduction in bead count is consistent with the results for the anharmonic oscillator in Fig.~4, we shall confine our calculations to the cheaper Eco path integral from this point on.

\subsection{Water in MOF-801}

We now use the Eco method to calculate proton momentum distributions for water confined in MOF-801 at low and high loadings of 20 and 110 water molecules per unit cell, respectively. MOF-801 has attracted considerable interest for atmospheric water harvesting.\cite{Kim2017,Lamaire2024} These calculations are significantly more demanding than those for hexagonal ice because simulating the motion of both the framework atoms and the adsorbed water molecules requires a much larger simulation cell. We reduce the cost by combining economised path integrals with the \texttt{PET-MAD-S 1.6} machine-learned potential.\cite{Pozdnyakov2023,Mazitov2025,Malosso2026}

\begin{figure}[b]
    \centering
    \resizebox{1\columnwidth}{!}{\includegraphics{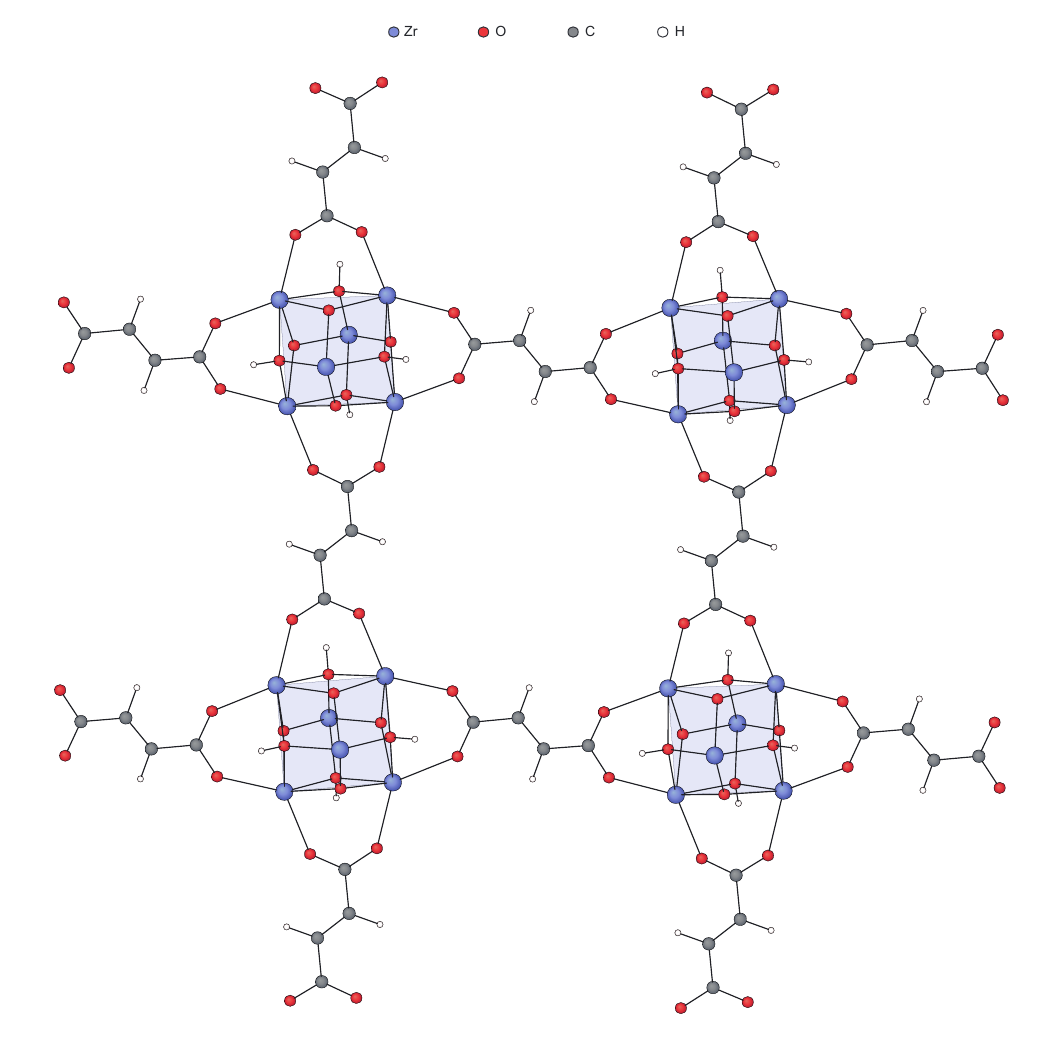}}

    \caption{Crystal structure of MOF-801. Blue, red, grey, and
    white spheres represent Zr, O, C, and H atoms, respectively.
    The figure was generated using the \texttt{xyzrender}
    package.\cite{Goodfellow2026}{}}

    \label{fig:6}
\end{figure}
\begin{figure}[htbp]
    \centering
    \resizebox{1\columnwidth}{!}{\includegraphics{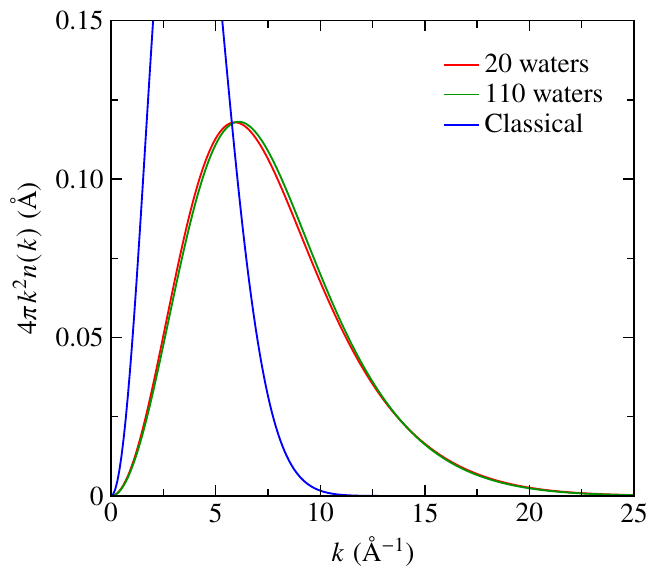}}

    \caption{Radial proton momentum distribution $4\pi k^2n(k)$ for water in MOF-801 at 300~K, where $k=p/\hbar$ and $n(k)$ denotes the spherically averaged momentum density in $k$-space.}

    \label{fig:7}
\end{figure}

The 20- and 110-water systems contain 372 and 642 atoms, respectively. We used a cubic cell with $a=18.346\,\mathring{\mathrm{A}}$, taken from the MOF-801 structure of Lamaire {\em et al.}\cite{Lamaire2024} The framework structure is shown in Fig.~6. The same cell was used for both loadings, allowing the proton momentum distributions to be compared at a common framework volume. All framework and water atoms were allowed to move while the cell dimensions were held fixed. The simulations were carried out in the NVT ensemble using the PILE-G thermostat, with global stochastic rescaling of the centroid velocity.\cite{Bussi2007,Ceriotti2010} We used $P=16$ beads for all atoms, with an open Eco path for one proton in each water molecule and closed Eco paths for all remaining atoms. The Eco fitting cutoff was $4000\,\mathrm{cm}^{-1}$.

The resulting radial proton momentum distributions of water in MOF-801 at 300~K (Fig.~7) are remarkably similar to that of hexagonal ice at 271~K (Fig.~\ref{fig:5}), even in the high-momentum tail. The MOF-801 distributions peak near $k=6\,\mathring{\mathrm{A}}^{-1}$, compared with about $3.5\,\mathring{\mathrm{A}}^{-1}$ for the classical Maxwell--Boltzmann distribution at 300~K. The mean proton kinetic energies obtained from the second moments are $150.4$ and $150.9\,\mathrm{meV}$ for 20 and 110 water molecules per cell, respectively, about 3.9 times the classical value of $38.8\,\mathrm{meV}$ at 300~K. Equating the mean of these two kinetic energies to $3k_{\mathrm B}T/2$ gives an effective classical temperature of about 1165~K. The Maxwell--Boltzmann distribution at this temperature is close to the quantum distributions near their peaks but falls off more rapidly in the tail. If it were not for this tail discrepancy, the radial proton momentum distribution could be reconstructed directly from the mean proton kinetic energy.

\begin{table}[b]
\centering
\renewcommand{\arraystretch}{1.2}
\caption{Principal widths $\sigma_1\leq\sigma_2\leq\sigma_3$ of the anisotropic Gaussians whose radial distributions fit the proton momentum distributions of water in MOF-801 at 300~K (Fig.~7). The widths are given in $\mathring{\mathrm{A}}^{-1}$, and the uncertainties are the standard deviations of the widths obtained by fitting four separate segments of each simulation.}
\label{tab:eco_gaussian_300K}
\vspace{0.5em}
\begin{tabular}{lccc}
\hline
Waters/cell & $\sigma_1$ & $\sigma_2$ & $\sigma_3$ \\
\hline
20  & $2.984 \pm 0.023$ & $3.850 \pm 0.040$ & $6.972 \pm 0.049$ \\
110 & $3.247 \pm 0.044$ & $3.902 \pm 0.055$ & $6.846 \pm 0.022$ \\
\hline
\end{tabular}
\end{table}

The quantum radial proton momentum distributions for 20 and 110 water molecules per unit cell almost coincide in Fig.~7. Increasing the loading shifts the peak slightly towards higher momentum, with little change in the overall profile. The spherical average of an anisotropic Gaussian reproduces each distribution to graphical accuracy, with the fitted principal values given in Table~\ref{tab:eco_gaussian_300K}. At higher loading, $\sigma_1$ increases and $\sigma_3$ decreases, while the change in $\sigma_2$ is comparable to the statistical error in the fit. The increase in $\sigma_1$ may reflect stronger proton confinement at higher loading, while the decrease in $\sigma_3$ is consistent with a softening of the O--H stretch. However, both effects are small, and their impact on the radial proton momentum distribution is almost negligible. Deep inelastic neutron scattering could readily distinguish the quantum and classical momentum distributions but it is unlikely to have the sensitivity to resolve such a small loading effect.

\subsection{Proton momentum distribution in KDP}

Finally, we consider the proton momentum distribution in crystalline potassium dihydrogen phosphate at 130~K. Neutron Compton scattering measurements at this temperature have been interpreted as providing evidence that the proton is delocalised over two sites along the hydrogen bond.\cite{Reiter2002a} We compare the calculated and measured momentum profiles along the bond to see whether the Eco calculation reproduces the minimum and secondary maximum on which this interpretation is based.

We began by constructing a periodic $2\times2\times2$ supercell containing 32 $\mathrm{KH_2PO_4}$ formula units from the structure that Nelmes {\em et al.}\ measured by neutron diffraction at 127~K.\cite{Nelmes1982} The tetragonal unit cell has lattice parameters $a=b=7.4264\,\mathring{\mathrm{A}}$ and $c=6.931\,\mathring{\mathrm{A}}$. We placed the two protons donated by each phosphate group along separate O--H$\cdots$O bonds, with one proton on each bond. We chose a disordered arrangement in which the vector sum of the proton displacements from their bond midpoints is zero. We used an open path for one tagged proton and closed paths for the remaining 255 nuclei, and performed separate simulations with $P=16$, 32, and 64. The interatomic interactions were calculated using the universal \texttt{PET-MAD-S~1.6.0} machine-learned potential.\cite{Pozdnyakov2023,Mazitov2025,Malosso2026}

For each bead number, the open-chain normal-mode frequencies were determined before the simulation using the Levenberg--Marquardt Eco fit described in Sec.~II. From their measured proton momentum distribution along the hydrogen bond, Reiter {\em et al.}\ inferred an effective one-dimensional potential with an energy gap of $5088\,\mathrm{cm}^{-1}$ between its ground and third excited states.\cite{Reiter2002a} We therefore chose an Eco fitting cutoff of $6000\,\mathrm{cm}^{-1}$, corresponding to $x_{\max}=\beta\hbar\omega_{\max}=66.405$ at 130~K.  The same cutoff was used to calculate standard Eco frequencies for the closed paths.\cite{Zeng2026}

The canonical ensemble at 130~K was sampled using a PILE-G thermostat with a centroid relaxation time of $10\,\mathrm{fs}$. The equations of motion were integrated using the OBABO splitting, with exact propagation of the free normal modes and a time step of $0.5\,\mathrm{fs}$. For each bead number, the initial momenta were sampled independently from the thermal distribution. The first $4\,\mathrm{ps}$ of each trajectory was discarded for equilibration, and the next $8\,\mathrm{ps}$ was used to assess convergence with bead number. For comparison with experiment, we extended the $P=32$ trajectory and calculated the proton momentum profile along the hydrogen bond from $40\,\mathrm{ps}$ of production data.

\begin{figure}[t]
    \centering
    \resizebox{1\columnwidth}{!}{\includegraphics{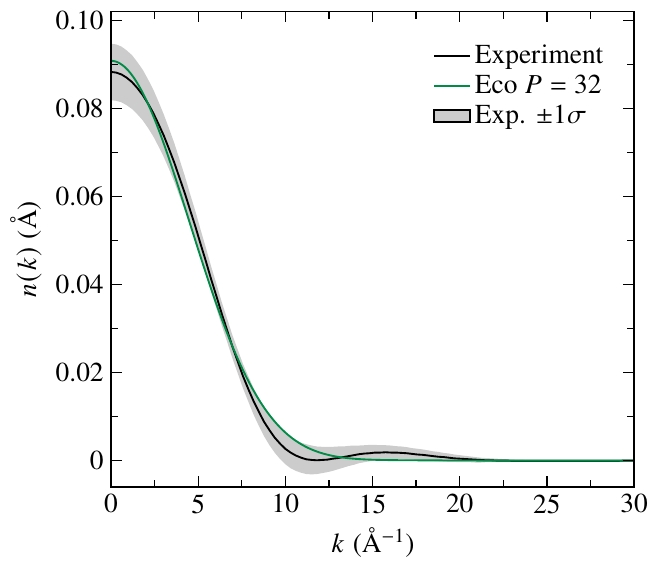}}
    \caption{Proton momentum profile along the hydrogen bond in KDP at $130\,\mathrm{K}$ from the neutron Compton scattering measurements of Reiter \textit{et al.}\cite{Reiter2002a} (black) and from  Eco calculations with $P=32$ (green). Each profile is normalised so that $2\int_0^{k_{\max}} n(k)\,\mathrm{d}k=1$, with $k_{\max}=30\,\mbox{\AA}^{-1}$. The shaded band shows the experimental $\pm 1$ standard deviation bounds.}
    \label{fig:kdp_profile}
\end{figure}

To compare with the neutron Compton scattering measurements of Reiter \textit{et al.} at $130\,\mathrm{K}$, we used a fixed frame with $x$ parallel to the crystal $c$ axis and $z$ along the projection onto the $ab$ plane of the tagged proton's O$\cdots$O bond. Fig.~\ref{fig:kdp_profile} compares the experimental momentum profile along the hydrogen bond with the $P=32$ open-path Eco result. Each profile is normalised to unit area over $-30 \leq k_z \leq 30\,\mbox{\AA}^{-1}$, and only the $k_z\geq0$ half is shown. The shaded band shows the published experimental one-standard-deviation bounds. We have checked that the statistical and bead-convergence errors in our calculation are significantly smaller than the experimental uncertainties.

The $P=32$ Eco profile has nearly the same width as the experimental profile and lies within the shaded uncertainty band around the main peak. It is slightly above the band near $9\,\mbox{\AA}^{-1}$ and below it near $17\,\mbox{\AA}^{-1}$. The earlier calculation of Yang \textit{et al.},\cite{Yang2024} based on a machine-learned potential trained specifically on density functional data for KDP, gave a profile that agrees with our PET result to graphical accuracy. Neither calculation reproduces the weak oscillation in the experimental tail, the amplitude of which is comparable to the experimental uncertainty.

Reiter \textit{et al.}\ interpreted the minimum and secondary maximum in their measured profile as evidence of coherent proton delocalisation across the hydrogen bond.\cite{Reiter2002a} In a symmetric one-dimensional double well, the momentum distribution can exhibit these features when the thermal energy $k_{\mathrm B}T$ is below the ground-state tunnelling splitting $\Delta E$. However, the interference responsible for the features is progressively suppressed within the tunnelling doublet when $k_{\rm B}T$ becomes large compared with $\Delta E$.

It is not so clear that this simple picture applies to KDP because of the topology of its hydrogen bonding network. Transferring a single proton across a hydrogen bond changes the number of protons associated with the two neighbouring phosphate groups from two each to one and three. Tunnelling between configurations that preserve two protons per phosphate group therefore requires correlated proton motion, and calculations by Koval \textit{et al.}\cite{Koval2002} indicate that the heavier ions move as well. The two hydrogen bonding sites can still give distinct peaks in the position density of each proton under these circumstances, but the interference that gives rise to structure in its momentum profile will be weakened if the configurations of the other nuclei have little quantum overlap between the two sites. Thus the momentum profile of the proton can remain free of oscillations even in the presence of coherent collective tunnelling motion.

A cut through the momentum distribution of a single proton, such as that used by Reiter \textit{et al.},\cite{Reiter2002a} cannot be inverted to obtain a potential for this collective motion. Momentum-resolved inelastic neutron scattering measurements of the coherent dynamic structure factor $S_{\rm coh}(\mathbf{q},\omega)$ might be sensitive to it,\cite{Todate1993} but we cannot predict how revealing these measurements would be because $S_{\rm coh}(\mathbf{q},\omega)$ is not accessible from the present NVT Eco simulations. A multidimensional ring-polymer instanton calculation\cite{Richardson2011} of the collective tunnelling paths in KDP would probably be the best way to shed more light on the situation.

\section{Conclusion}

We have extended the economised path integral approach to open paths by fitting the finite $P$ Eco frequencies to the fully converged harmonic mean-square radius of gyration and end-to-end variance of the open polymer chain. The resulting formulation retains the usual open-chain normal modes and requires only standard evaluations of the physical potential and forces. For a one-dimensional quartic oscillator, we have shown that 8 Eco beads give agreement with a diagonalisation benchmark comparable to that obtained with 32 Trotter beads. For hexagonal ice at 271~K, a 16-bead Eco calculation closely reproduces a 64-bead Trotter reference calculation. In both benchmarks, the Eco method thus gives comparable accuracy in the momentum distribution with one quarter as many beads.

We have combined the open-path Eco method with the \texttt{PET-MAD-S} machine-learned potential to calculate proton momentum distributions for water confined in MOF-801 and for potassium dihydrogen phosphate (KDP).\cite{Malosso2026,Mazitov2025} In MOF-801, increasing the water loading from 20 to 110 molecules per unit cell has very little effect on the radial proton momentum distribution. Deep inelastic neutron scattering can distinguish the quantum distribution from the classical Maxwell--Boltzmann distribution, but is unlikely to have the sensitivity to resolve such a small loading effect. In KDP, the calculated profile along the hydrogen bond agrees with experiment around the main peak but does not reproduce the weak oscillation in the experimental tail, the amplitude of which is comparable to the experimental uncertainty. It would be interesting if more precise neutron Compton scattering measurements were to show that this oscillation is real despite its absence from the present (and previous\cite{Yang2024}) calculations.

\begin{acknowledgments}
The calculations have been performed using the facilities of the Scientific IT and Application Support Center of EPFL. HZ and MC acknowledge support by the NCCR Separations, a National Centre of Competence in Research funded by the Swiss National Science Foundation (grant number 229280).
\end{acknowledgments}

\section*{Data Availability}
The economised open-path method introduced in this work
is implemented in \texttt{i-PI} version~4.0.rc1, which is
publicly available at
\url{https://pypi.org/project/ipi/4.0rc1/}.

\makeatletter
\let\selectlanguage\@gobble
\makeatother

\end{document}